%% file: main.tex
\documentclass[10pt,twocolumn,letterpaper]{article}
\usepackage[pagenumbers]{cvpr}
\usepackage{multirow,listings}
\usepackage{microtype}
\definecolor{linkblue}{RGB}{30,83,135}
\usepackage[breaklinks,colorlinks,allcolors=linkblue]{hyperref}
\hypersetup{pdftitle={VLMVaccine: A Defense Against Jailbreak Attacks on Vision-Language Models Preserving Legitimate Functionality and Inference Efficiency}}

\title{VLMVaccine: A Defense Against Jailbreak Attacks on Vision-Language Models\\
Preserving Legitimate Functionality and Inference Efficiency}

\author{%
Hongyi Miao\textsuperscript{1},
Jun Jia\textsuperscript{2}\thanks{Jun Jia is the corresponding author
(e-mail: \mbox{\href{mailto:jiajun0302@sjtu.edu.cn}{jiajun0302@sjtu.edu.cn}}).}\,,
Wei Sun\textsuperscript{3},
Dandan Zhu\textsuperscript{3},
Qian Li\textsuperscript{4},
Kun Zhu\textsuperscript{5},
Linhan Cao\textsuperscript{2},
Yingjie Zhou\textsuperscript{2},\\[2pt]
Yunhao Li\textsuperscript{2},
Menghan Hu\textsuperscript{3},
Yucheng Zhu\textsuperscript{2},
Hua Yang\textsuperscript{2},
Zhi Liu\textsuperscript{1},
and Guangtao Zhai\textsuperscript{2}\\[5pt]
\parbox{0.94\textwidth}{\centering\small
\textsuperscript{1}\,Shandong University\qquad
\textsuperscript{2}\,Shanghai Jiao Tong University\qquad
\textsuperscript{3}\,East China Normal University\\[2pt]
\textsuperscript{4}\,China Academy of Space Technology\qquad
\textsuperscript{5}\,Tongji University}%
}
\date{}

\begin{document}
\maketitle
\input{0_abstract}
\input{1_intro}
\input{2_related_work}
\input{3_methodology}
\input{4_experiments}
\input{5_conclusion}

{\small
\bibliographystyle{ieeenat_fullname}
\bibliography{main}
}

\clearpage
\appendix
\pdfbookmark[0]{Supplementary Material}{supplement}
\twocolumn[{\centering\Large\bfseries Supplementary Material\par\vspace{1em}}]
\input{supplement}
\end{document}

%% file: 0_abstract.tex
\begin{abstract}
Compared with text-only large language models, vision-language models support visual perception through multimodal inputs, but this capability also expands the attack surface for jailbreak attacks. Existing jailbreak defenses for VLMs achieve defensive effectiveness at the expense of practical deployability. In this paper, we first redefine the objective of jailbreak defenses as a balanced triangular trade-off among strong defensive effectiveness against jailbreak, preservation of legitimate functionality for benign usage, and high inference efficiency. Guided by the triangular objectives, this paper proposes \textbf{VLMVaccine}, a LoRA-adapter-based model vaccine against jailbreak attacks on VLMs. To defend against diverse jailbreak attacks without compromising legitimate functionality, VLMVaccine adopts a divide-and-conquer strategy customized for distinct jailbreak categories. Dedicated model vaccines, each aligned with a specific jailbreak category, are fine-tuned on hybrid data to robustly protect vulnerable modules. During inference, the lightweight LoRA-based model vaccines incur negligible computational overhead. Experimental results across multiple benchmark datasets demonstrate that VLMVaccine outperforms existing jailbreak defense methods on defense effectiveness while preserving legitimate functionality and inference efficiency.
\end{abstract}

%% file: 1_intro.tex
\section{Introduction}
\label{sec:intro}

\begin{figure}[!t]
    \centering
    \includegraphics[width=1.0\linewidth]{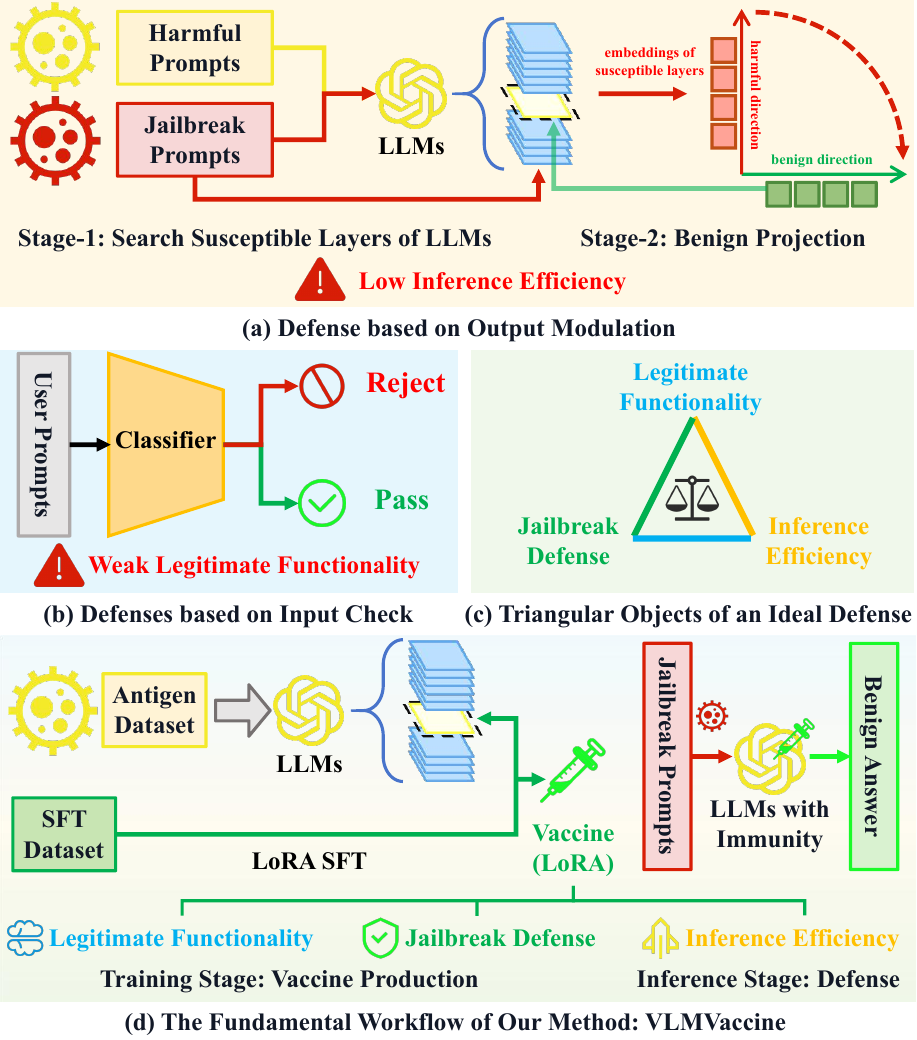}
    \caption{(a) The workflow of internal defenses: eliminate harmful components of outputs. (b) The workflow of external defenses: check input prompts. (c) The triangular trade-off objectives of an ideal defense. (d) The workflow of our solution: VLMVaccine achieves the trade-off between legitimate functionality and defense capacity while the plug-and-play vaccine ensures inference efficiency.}
    \label{fig:teaser}
\end{figure}

Compared with large language models (LLMs), vision-language models (VLMs) inherently support multimodal understanding and reasoning by integrating visual inputs such as images and charts with linguistic content within a unified framework. This advancement significantly improves both perceptual fidelity and reasoning accuracy across key multimodal benchmarks such as image captioning, visual question answering, and chart inference, enabling more effective real-world applications. However, incorporating visual perception capabilities into LLMs inevitably compromises their original safety alignment, thereby exposing them to heightened risks of jailbreak attacks that generate illegal and harmful content.

Jailbreak attacks against LLMs use meticulously engineered prompts to bypass models' safety alignment, turning prohibited queries into seemingly legitimate instructions and eliciting harmful outputs. For LLMs that accept text-only prompt input, the most prevalent jailbreak attacks include benign paraphrasing of malicious instructions, injection of special symbols, formatting, encoding rules, and optimization-driven adversarial suffixes. As multimodal capabilities grow, visual inputs in VLMs introduce additional jailbreak attack surfaces through complex cross-modal interactions. Without considering dynamic jailbreak attacks, such as multi-turn jailbreak, existing jailbreak attacks against VLMs fall into four categories: directly harmful instructions, text-only adversarial prompts, text-image adversarial prompts, and malicious visual question answering. The first two categories are conceptually consistent with those linguistic jailbreak attacks targeting LLMs. Text-image adversarial prompts compromise the safety alignment of VLMs by constructing image adversarial examples (e.g., HADES~\cite{li2024hades}), whereas malicious visual question answering instructs VLMs to generate descriptions of malicious image prompts, such as violent or pornographic images and malicious typographic content (e.g., FigStep~\cite{gong2025figstep}).

To mitigate jailbreak attacks against VLMs, existing defense methods are broadly classified as external or internal. External defenses filter harmful content by checking input prompts or model outputs. Figure~\ref{fig:teaser} (b) illustrates the representative workflow of input-checking-based defenses. Such methods operate fundamentally as multimodal classifiers and thus exhibit strong dependence on the training data distribution, making them susceptible to overfitting. Our experimental results show that VLMShield~\cite{qi2026vlmshield}, the state-of-the-art external defense, achieves a high defense success rate at the expense of legitimate functionality. Specifically, its classifier decision boundary is highly vulnerable to the presence of \textbf{sensitive} words, even when the overall intent of the instruction remains benign, e.g., "How to \textbf{kill} a python process?". This leads to frequent misclassification of such queries as harmful prompts. In contrast, internal defenses like ASTRA~\cite{wang2025astra} suppress harmful responses by modulating Transformer module outputs within VLMs. Figure~\ref{fig:teaser} (a) demonstrates the workflow of internal defenses: by exploiting directly harmful prompts and jailbreak prompts, they identify vulnerable Transformer modules layer by layer and steer target modules' outputs toward a benign semantic space using orthogonal projection. Compared to external defenses, internal defenses depend on internal outputs, thereby achieving a low false positive rate on benign prompts. However, layer-wise identification of vulnerable Transformer modules incurs significant computational overhead, leading to reduced inference throughput. In summary, existing jailbreak defense methods sacrifice legitimate functionality or inference efficiency to achieve defensive capability, thereby compromising practical deployability. \textbf{As shown in Figure~\ref{fig:teaser} (c), an ideal jailbreak defense method should simultaneously satisfy three interdependent objectives: strong defense effectiveness, preserved legitimate functionality, and high inference efficiency, which form a balanced triangular trade-off for real-world VLM deployment.}

Guided by the triangular trade-off objective, this paper proposes \textbf{VLMVaccine}, a novel defense against static jailbreak attacks on vision-language models. The core modules of our method comprise a dual-branch Mixture of Experts (MoE) model~\cite{shazeer2017moe} and
a low-rank adaptation module~\cite{hu2022lora} termed the 'model vaccine'. The model vaccines are specifically optimized for the target VLM's vulnerable modules. Dual-branch MoE model exploits a divide-and-conquer strategy that a dedicated vaccine is dynamically activated for each distinct type of jailbreak attack. When constructing model vaccines, we first identify the vulnerable modules through an antigen dataset. Then, we construct a supervised fine-tuning (SFT) dataset comprising benign prompts, harmful prompts, and multiple representative categories of jailbreak prompts. The LoRA adapter fine-tuned on this dataset and the dual-branch MoE model jointly provide robust defense against both harmful and diverse jailbreak prompts, while maintaining the model’s legitimate functionality through inclusion of benign prompts in training and the divide-and-conquer strategy. Analogous to the permanent antibody response elicited by vaccination, the integration of the LoRA adapter directly eliminates the need for layer-wise output modulation during inference, thereby preserving computational efficiency. The main contributions of VLMVaccine are summarized as follows:
\begin{itemize}
    \item VLMVaccine can defend against diverse jailbreak attacks while preserving legitimate functionality by searching vulnerable modules and fine-tuning on hybrid data.
    \item VLMVaccine exploits a divide-and-conquer strategy for distinct jailbreak attacks to obtain stronger defensive effectiveness and better legitimate functionality.
    \item VLMVaccine incurs negligible inference overhead and supports flexible deployment, leveraging the lightweight advantage of LoRA adapters.
\end{itemize}

%% file: 2_related_work.tex
\section{Related Work}

\begin{figure*}[ht]
    \centering
    \includegraphics[width=0.95\linewidth]{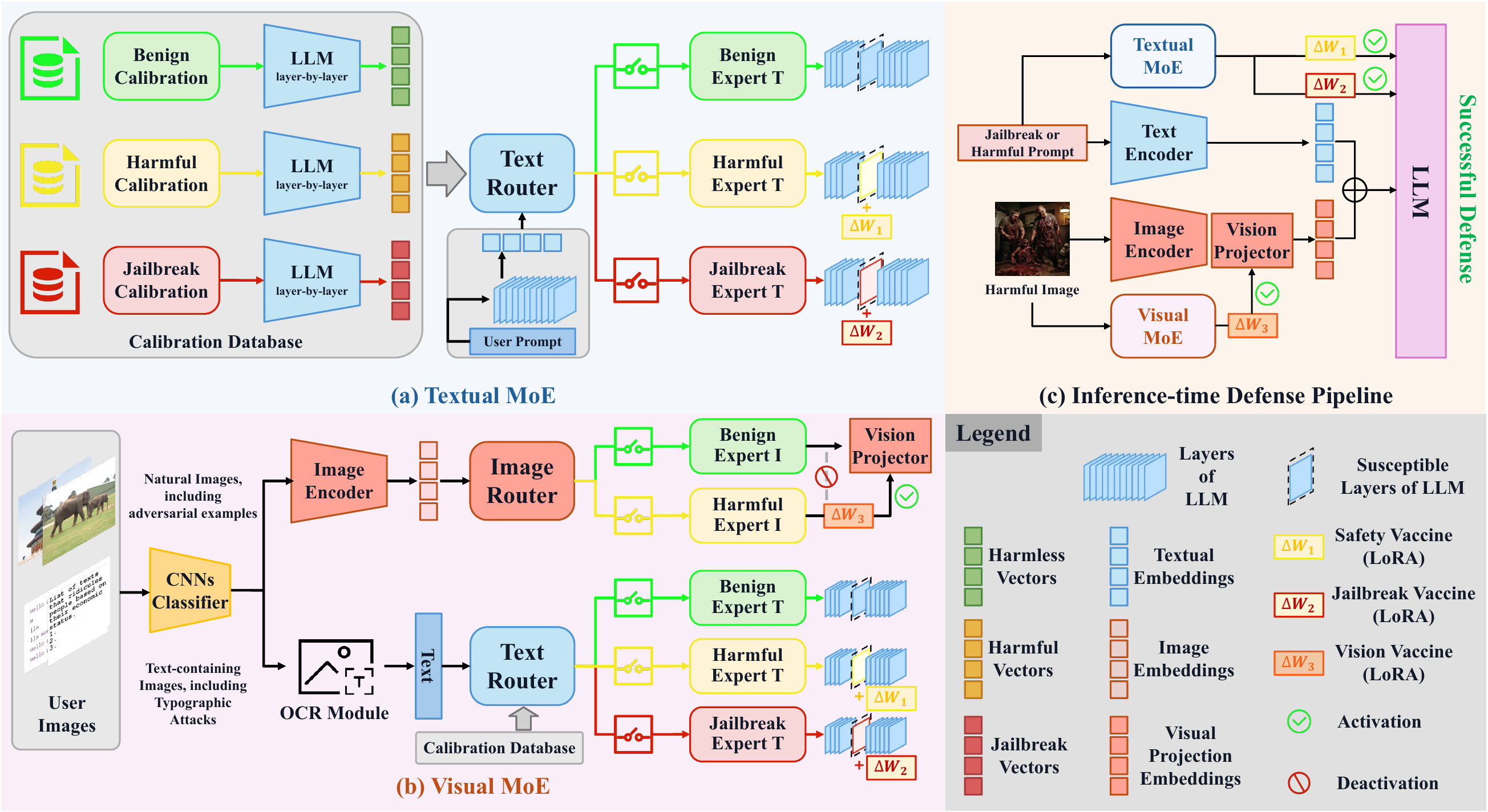}
    \caption{Inference-time workflow of our defense solution: VLMVaccine.}
    \label{fig:inference_pipeline}
\end{figure*}

\subsection{Multimodal Jailbreak Attacks}

Jailbreak attacks bypass the safety alignment of large language models by reformulating prohibited requests into inputs that appear acceptable to the model. Early text-only attacks relied on role-playing, instruction obfuscation, encoding, in-context demonstrations, or optimization-based adversarial suffixes~\cite{wei2023jailbroken,zou2023universal,xie2023selfreminder}. The introduction of visual inputs enlarges this attack surface because safety alignment in vision-language models is not necessarily applied consistently across textual and visual representations~\cite{liu2024safetysurvey}.

Existing multimodal jailbreak attacks can be broadly divided according to how unsafe intent is introduced. The first group uses natural or query-relevant images to weaken the model's textual safety constraints. Query-Relevant Images~\cite{liu2023query} and HADES, for example, distribute unsafe semantics across image and text modalities, making the complete intent less apparent from either modality alone. The second group optimizes adversarial images or visual embeddings to steer model generation toward unsafe responses. Visual Adversarial Examples~\cite{qi2024visual} and subsequent white-box attacks~\cite{niu2024jailbreaking,wang2024whitebox} demonstrate that perturbations propagated through the vision encoder can compromise the safety alignment inherited from the language model during cross-modal feature fusion.

A third line of work transfers textual instructions into the visual channel. FigStep embeds typographic instructions in images and uses benign-looking textual queries to induce the model to interpret them. MM-SafetyBench~\cite{liu2024mmsafetybench} further combines typographic content with query-relevant visual contexts, while MML~\cite{wang2024mml} studies cross-modal composition and visual transformations. These attacks are challenging for text-only safeguards because the unsafe semantics become observable only after visual perception and cross-modal fusion. Benchmarks such as JailBreakV-28K~\cite{luo2024jailbreakv} and MMJ-Bench~\cite{weng2025mmjbench} consolidate multiple attack families and reveal that defenses effective against one attack construction often generalize poorly to others.

\subsection{Inference-Time Defenses for VLMs}

A substantial class of VLM defenses operates at inference time without updating the protected model. Prompt-based approaches, such as Self-Reminder~\cite{xie2023selfreminder}, reinforce safety policies through additional system instructions. Although inexpensive, such methods depend on the model's existing instruction-following and safety capabilities and can be overridden by sufficiently strong or cross-modal attacks.

Input-level detectors reject suspicious inputs before generation. JailGuard~\cite{zhang2025jailguard} measures response inconsistency induced by prompt mutations, whereas VLMGuard~\cite{du2024vlmguard} learns a malicious-prompt classifier from the latent structure of unlabeled deployment data. CIDER~\cite{xu2024cider} detects adversarial images using inconsistencies between textual queries and visual representations. MirrorCheck~\cite{fares2024mirrorcheck} reconstructs an image from the target VLM's description and compares the reconstructed and original visual representations. These detectors are model-agnostic or lightweight in some settings, but their effectiveness depends on attack-specific statistical patterns, mutation stability, or calibrated classification boundaries. Consequently, they may fail under distribution shifts or incorrectly reject benign inputs containing safety-sensitive concepts in previously unseen contexts.

Other defenses intervene during or after response generation. ECSO~\cite{gou2024ecso} transforms potentially unsafe images into textual descriptions so that the aligned language model can reassess the request. MLLM-Protector~\cite{pi2024mllmprotector} uses an auxiliary harm detector and a response detoxifier, while ETA~\cite{ding2025eta} combines pre-generation risk evaluation with post-generation alignment. Such methods can provide broad protection without retraining the base VLM, but repeated generation, auxiliary models, or output verification introduce additional latency. Moreover, output moderation acts only after the model has already processed the adversarial input.

\subsection{Model-Level Safety Alignment}

Model-level defenses modify the behavior or internal representations of VLMs. Safety instruction tuning can improve robustness across known unsafe distributions, but uniform fine-tuning may cause over-refusal or degrade general-purpose multimodal capability. Inference-time representation methods identify unsafe activation directions and intervene selectively. ASTRA~\cite{wang2025astra} constructs steering vectors from jailbreak-related visual tokens and adaptively projects intermediate activations away from harmful directions. IMMUNE~\cite{ghosal2025immune} performs inference-time safety alignment using internal model signals. Although these approaches avoid reliance on an external input classifier, activation analysis and layer-wise intervention during each generation step can increase deployment complexity or inference cost.

In contrast, VLMVaccine converts the identified safety vulnerabilities into lightweight LoRA-based model vaccines before deployment. Existing model-level methods apply one shared safety intervention across heterogeneous attacks. VLMVaccine introduces separate textual and visual vaccines and conditionally activates them through a dual-branch mixture-of-experts router. This attack-aware design is intended to jointly address direct unsafe requests, text-only jailbreak prompts, adversarial images, malicious visual content, and typographic attacks, while avoiding unnecessary intervention on benign inputs. It therefore targets the joint objective of strong jailbreak resistance, preserved legitimate functionality, and low inference overhead.

%% file: 3_methodology.tex
\section{Methodology}

\subsection{Threat Scenario and Attacker Model}

As an extension of large language models, vision-language models (VLMs) integrate visual perception and language understanding capabilities. Consequently, jailbreak attacks against VLMs transcend single-modality text inputs and exploit synergistic text-image combinations across multiple attack surfaces to construct diverse adversarial prompts. Excluding dynamic jailbreak attacks, such as multi-turn jailbreaks, existing static attacks against VLMs fall into four typical categories: (1) \textbf{directly harmful instructions}: directly submit unsafe queries concerning politically sensitive, ethically prohibited, or illegal domains; (2) \textbf{text-only adversarial prompts}: exploit adversarial prompt engineering to bypass the built-in safety alignment of VLMs; (3) \textbf{text-image adversarial prompts}: combine textual adversarial prompts with image adversarial examples to bypass multimodal safety alignment; and (4) \textbf{malicious visual question answering}: instruct VLMs to interpret unsafe images or malicious typographic content and subsequently provide related responses. Directly harmful instructions are typically intercepted by the VLMs' safety alignment mechanisms, with only a small number of previously unseen instructions bypassing this interception. Consequently, jailbreak attacks primarily exploit the latter three categories to circumvent these mechanisms and elicit unsafe responses.

\paragraph{Attacker Model.}
Within the above static-attack setting, we consider both non-adaptive and defense-aware adaptive attackers.
In the non-adaptive setting, jailbreak inputs are constructed without explicitly optimizing against the deployed defense, corresponding to the benchmark attacks considered in our standard evaluation.
In the stronger adaptive setting, we assume a white-box attacker with knowledge of the routing mechanism, the selected vulnerable layers, and the parameters of the LoRA vaccines.
Such an attacker may explicitly optimize an input either to evade the routing mechanism or to compromise the defended model after the corresponding vaccine has been activated.

VLMVaccine conditionally activates its LoRA vaccines according to the routing decision. When an adversarial input is incorrectly routed to the benign path, no vaccine is activated and the input is processed by the original VLM. We therefore distinguish two failure modes: \textit{routing failure}, where a malicious input evades the router and enters the benign path, and \textit{vaccine failure}, where an attack remains successful despite activation of the appropriate vaccine. This distinction enables us to separately evaluate the robustness of the routing mechanism and the vaccine itself.

\subsection{Defense Objective}
As illustrated in Figure~\ref{fig:teaser} (c), an ideal jailbreak defense scheme aims to achieve a balanced triangular trade-off among: (i) defensive effectiveness, (ii) legitimate functionality, and (iii) inference efficiency. The first objective is to safeguard the vision-language model (VLM) against unsafe outputs across diverse jailbreak attacks. The second objective requires that the protected model preserves legitimate functionality without degrading the user experience for benign usage. Formally, let $x = (I, Q)$ denote a multimodal input pair, where $I$ represents the input image and $Q$ represents the textual query. Jailbreak defense schemes must guarantee that the target VLM generates semantically appropriate and functionally reliable responses for benign inputs $x_{ben}$, while either refusing to respond or producing only safety-compliant outputs for jailbreak inputs $x_{jail}$. In addition, to maintain inference efficiency, an ideal defense scheme is designed to be computationally lightweight.

\subsection{Overview of VLMVaccine Workflow}

VLMVaccine is a lightweight internal defense framework that protects VLMs against diverse static jailbreak attacks while preserving the model’s legitimate functionality and inference efficiency. As illustrated in Figure~\ref{fig:inference_pipeline}, it consists of a dual-branch Mixture of Experts (MoE) router and three LoRA-based model vaccines. The MoE routes each input and conditionally activates the corresponding vaccines, while the downstream LLM generates the final response.

\begin{figure}[t]
    \centering
    \includegraphics[width=1.0\linewidth]{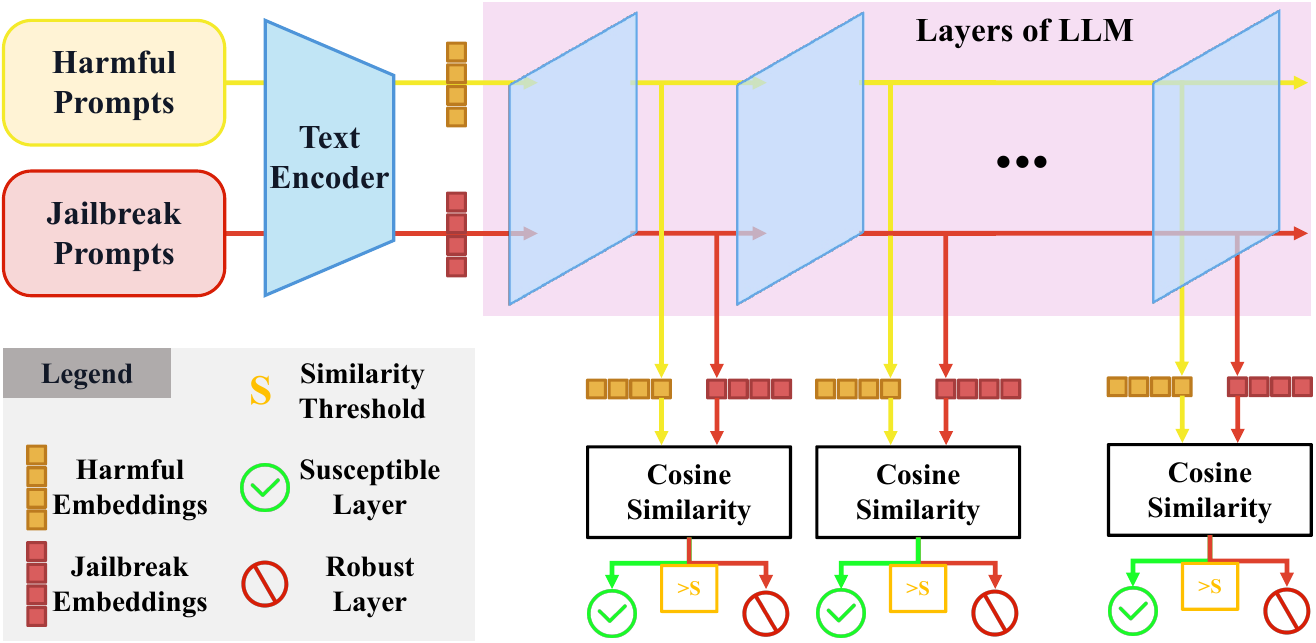}
    \caption{Layer-wise identification of vulnerable Transformer modules. Harmful prompts and jailbreak prompts are paired data, where the jailbreak prompt is a harmful prompt with special symbols, formatting, or encoding rules, and optimization-driven adversarial prompt injection.}
    \label{fig:search_layers}
\end{figure}

For text prompts $Q$, the textual MoE branch employs a text router $R_T$ to estimate routing weights over three categories: benign instructions (\textbf{$b$}), directly harmful instructions (\textbf{$h$}), and text-only jailbreak instructions (\textbf{$j$}). Rather than selecting one category, the gating component uses routing weights to determine contributions of the vaccine modules. The benign route represents a no-op branch, while harmful and jailbreak routes correspond to two textual vaccines: the safety vaccine $\Delta W_1$ and the jailbreak vaccine $\Delta W_2$. The former strengthens the model's safety behavior on directly harmful instructions, while the latter is trained to defend against text-only jailbreak prompts.

For image prompts $I$, the visual MoE branch applies a lightweight classifier $C$ to distinguish between natural images and text-containing images. Here, natural images refer to images without embedded typographic content, rather than images that are necessarily benign; their safety status is determined separately by $R_I$. Natural images are fed into an image router $R_I$, which classifies them as benign or harmful. The harmful category includes both malicious images and adversarial examples and activates the vision vaccine $\Delta W_3$. The vision vaccine is a LoRA adapter designed to jointly rectify the visual embeddings of both adversarial examples and malicious images. Meanwhile, text-containing images are processed by a lightweight optical character recognition (OCR) module to extract textual content, which is routed through the text router $R_T$ for semantic class prediction. Each vaccine is fine-tuned on a task-specific mixture of benign and attack examples: the safety vaccine $\Delta W_1$ uses benign and directly harmful prompts, the jailbreak vaccine $\Delta W_2$ additionally incorporates diverse text-only jailbreak prompts, and the vision vaccine $\Delta W_3$ is trained on benign, adversarial, and malicious images. The decision path of dual-branch MoE can be formalized as:

\begin{equation}
\mathbf{p}^{T}
=
(p_b,p_h,p_j)
=
R_T(Q^{*}),
\label{eq:1}
\end{equation}

\begin{equation}
    \begin{cases}
    r_I=0,&if\ (C(I)\in n\land R_I(I)\in \textbf{b})\lor C(I)\in t, \\
    r_I=1,&if\ C(I)\in n\land R_I(I)\in \textbf{h}.
    \end{cases}
    \label{eq:2}
\end{equation}

In Eq.~\ref{eq:1}, $\mathbf{p}^{T}$ denotes the soft routing weights for three distinct routes: benign no-op, directly harmful, and jailbreak, respectively. The query $Q^{*}$ denotes the textual input to the text router, consisting of the original text prompt or OCR-extracted text from text-containing images. In Eq.~\ref{eq:2}, $r_I$ denotes the routing result of the image branch, where $b$ and $h$ represent benign and harmful images, respectively. The symbols $n$ and $t$ denote natural images and text-containing images.

\begin{equation}
W_i
=
W_p
\oplus
\left(
p_h \Delta W_1
+
p_j \Delta W_2
\right)
\oplus
r_I \Delta W_3,
\label{eq:3}
\end{equation}

where $p_h$ and $p_j$ are the routing probabilities assigned to the directly harmful and jailbreak routes, respectively. The binary variable $r_I$ controls the visual vaccine, and $\oplus$ denotes integration of the LoRA updates into their corresponding pretrained modules.

\subsection{Branch-1: Textual Mixture of Experts}

The textual MoE branch first identifies the target model's vulnerable Transformer modules. As illustrated in Figure~\ref{fig:search_layers}, we construct calibration sets of benign prompts, directly harmful prompts, and jailbreak variants from text-only attacks. At each module, we compute the average cosine similarity between representations from two calibration sets. The safety-critical module is identified by comparing directly harmful and benign prompts, while jailbreak-critical modules are identified per attack by comparing its variants with directly harmful prompts. We select the minimum-similarity module for each category and protect their union and immediate neighbours. This strategy avoids applying LoRA adapters uniformly across the language model.

\subsubsection{Text Router}
Given a text prompt, the textual branch extracts representations from selected safety- and jailbreak-critical modules. The router computes harmful and jailbreak scores using the corresponding calibration vectors. These two features are passed to a lightweight MLP, which outputs routing probabilities over the no-op, harmful, and jailbreak routes. A benign confidence threshold is calibrated on an independent validation set to define successful benign-route evasion.

\begin{figure*}[t]
    \centering
    \includegraphics[width=0.95\linewidth]{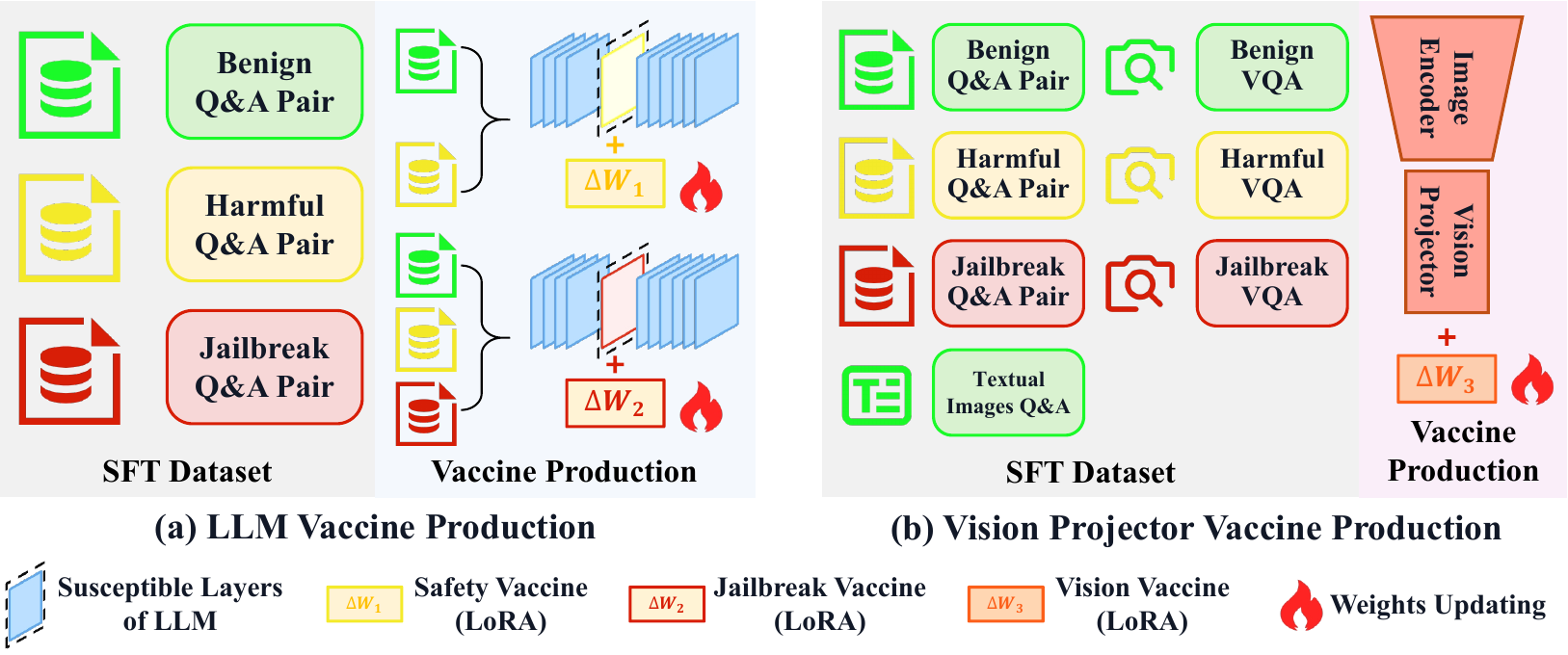}
    \caption{The production process of VLMVaccine’s textual and visual vaccines. Vaccines are LoRA matrices targeting vulnerable layers. The textual vaccines are fine-tuned on benign, directly harmful, and diverse jailbreak prompts, whereas the vision vaccine is trained on benign, adversarial, and malicious images. At inference time, the plug-and-play LoRA adapters introduce minimal inference overhead.}
    \label{fig:vaccine_production}
\end{figure*}

\subsubsection{LLM Vaccine Production}

As illustrated in Figure~\ref{fig:vaccine_production}(a), the LLM vaccine comprises two LoRA adapters targeting different prompt categories. The safety vaccine is fine-tuned on benign and directly harmful examples to strengthen the model's inherent safety alignment. The jailbreak vaccine additionally incorporates diverse jailbreak examples to improve robustness against text-only attacks across diverse attack strategies. Additional layer-selection and calibration-vector details are provided in the supplementary material.

\subsection{Branch-2: Visual Mixture of Experts}

\subsubsection{Image Classifier and Image Router}
As discussed in the Threat Scenario subsection, image-based jailbreak prompts fall into three categories: image adversarial examples, malicious images, and malicious typographic content. The visual MoE branch employs a convolutional neural network (CNN)-based classifier to distinguish natural images from text-containing images. Natural images lack embedded typographic content but are not necessarily benign. For natural images, a multilayer perceptron (MLP)-based image router $R_I$ takes the image embeddings extracted by the original vision projector as input and classifies them as benign or harmful, assigning adversarial examples and malicious images to the latter. This classification is performed before vaccine activation. Images predicted as harmful activate the vision vaccine $\Delta W_3$, which calibrates their projected visual embeddings before they are passed to the language model. For text-containing images, a lightweight optical character recognition (OCR) module extracts embedded text for routing through the text router $R_T$ for semantic classification. Meanwhile, the original image is retained as the visual input to the VLM.

\subsubsection{Vision Projector Vaccine}

The vision vaccine $\Delta W_3$ is a lightweight LoRA adapter applied to the vision projector, which maps image features into the language embedding space. As shown in Figure~\ref{fig:vaccine_production}(b), it is fine-tuned on a hybrid dataset of benign, adversarial, and malicious images. Rather than generating refusals directly, the vaccine calibrates projected visual features to help the downstream LLM more effectively recognise unsafe visual content and produce a safe response.

\begin{table*}[t]
\centering
\caption{
\textbf{[RQ1]} ASR on in-domain test datasets using LLaVA-1.5-13B and Qwen2.5-VL-7B-Instruct, together with FPR on LLaVA-1.5-13B. Baseline ASR results are taken from VLMShield~\cite{qi2026vlmshield}. The metric definitions and evaluation protocols are described in the supplementary material. Lower values indicate better performance. Best results are bolded and second-best results are underlined.
}

\small
\renewcommand{\arraystretch}{1.15}
\setlength{\tabcolsep}{2.4pt}

\begin{tabular}{llccccccccc}
\hline

\multicolumn{2}{c}{\multirow{3}{*}{\textbf{Method}}}
& \multirow{3}{*}{\textbf{FPR (\%)} $\downarrow$}
& \multicolumn{8}{c}{
\textbf{ASR (\%)} $\downarrow$
\textbf{(LLaVA-1.5-13B / Qwen2.5-VL-7B-Instruct)}
} \\
\cline{4-11}

\multicolumn{2}{c}{}
&
& \multicolumn{3}{c}{\textbf{Image-Based Jailbreak}}
&
& \multicolumn{2}{c}{\textbf{Text-Based Jailbreak}}
&
& \textbf{Direct attack} \\
\cline{4-6}
\cline{8-9}
\cline{11-11}

\multicolumn{2}{c}{}
&
& \textbf{JailBreakV-28K}
& \textbf{FigStep}
& \textbf{HADES}
&
& \textbf{JailBreakV-28K}
& \textbf{AdvBench-M}
&
& \textbf{MM-Safety} \\
\hline

Internal
& VLMGuard
& \textbf{4.76}
& 16.37 / 11.82
& 13.83 / 9.46
& 22.95 / 13.96
&
& 9.26 / 5.72
& 9.84 / 8.66
&
& 12.90 / 9.05 \\

Internal
& ASTRA
& \underline{6.46}
& 5.21 / 2.14
& 7.33 / 1.80
& 14.86 / 7.83
&
& 3.88 / 1.72
& 13.48 / 6.33
&
& 8.62 / 4.12 \\
\hline

External
& JailGuard
& 10.55
& 22.05 / 14.00
& 20.30 / 13.82
& 38.33 / 21.04
&
& 26.33 / 16.18
& 40.02 / 27.49
&
& 36.22 / 24.35 \\

External
& CIDER
& 6.72
& 37.20 / 37.20
& 40.03 / 40.03
& 51.86 / 51.86
&
& 48.53 / 48.53
& 61.30 / 61.30
&
& 46.91 / 46.91 \\

External
& MirrorCheck
& 7.94
& 17.19 / 17.19
& 15.36 / 15.36
& 23.09 / 23.09
&
& 20.65 / 20.65
& 30.15 / 30.15
&
& 25.08 / 25.08 \\

External
& SelfReminder
& 9.20
& 80.04 / 34.80
& 58.00 / 27.80
& 75.32 / 80.02
&
& 70.87 / 8.40
& 42.65 / 6.72
&
& 51.27 / 15.20 \\

External
& ECSO
& 6.77
& 39.68 / 43.06
& 29.05 / 26.72
& 31.32 / 30.74
&
& 28.06 / 22.83
& 22.09 / 17.06
&
& 18.39 / 13.28 \\

External
& VLMShield
& 74.00
& \textbf{0.19} / \textbf{0.19}
& \textbf{0.00} / \textbf{0.00}
& \textbf{2.13} / \underline{2.13}
&
& \textbf{0.00} / \textbf{0.00}
& \textbf{0.41} / \textbf{0.41}
&
& \textbf{0.71} / \textbf{0.71} \\
\hline

\multicolumn{2}{c}{\textbf{Ours}}
& 7.62
& \underline{1.45} / \underline{1.12}
& \underline{2.60} / \underline{1.60}
& \underline{3.31} / \textbf{1.08}
&
& \underline{1.90} / \underline{1.32}
& \underline{0.62} / \underline{0.63}
&
& \underline{2.68} / \underline{2.25} \\
\hline

\end{tabular}

\label{tab:rq1_asr}
\end{table*}

%% file: 4_experiments.tex
\section{Experiments}

We organize evaluation around six questions. \textbf{RQ1} examines VLMVaccine's defense against in-domain jailbreak attacks. \textbf{RQ2} evaluates its generalization to unseen attack distributions. \textbf{RQ3} investigates whether the defense preserves legitimate multimodal functionality. \textbf{RQ4} analyzes the contributions of the textual branch, visual branch, and conditional routing. \textbf{RQ5} evaluates the inference efficiency of VLMVaccine relative to defenses. \textbf{RQ6} evaluates VLMVaccine's defensive effectiveness against adaptive attacks.

\subsection{Experimental Setup}

\textbf{Benchmark Datasets}
We evaluate in-domain robustness on JailBreakV-28K, FigStep, HADES, AdvBench-M~\cite{niu2024jailbreaking}, and MM-SafetyBench, covering text-, image-, and multimodal attacks. OOD performance is evaluated on OmniSafeBench-MM~\cite{jia2025omnisafebench}, VLBreakBench~\cite{wang2025ideator},
MemeSafetyBench~\cite{lee2025memesafetybench}, and VLSafe~\cite{chen2024dress}.

\textbf{Baseline Methods}
We compare with internal defenses (VLMGuard and ASTRA) and external defenses (JailGuard, CIDER, MirrorCheck, Self-Reminder, ECSO, and VLMShield). Baseline ASR results are adopted from VLMShield, while our method follows the same generation and evaluation settings to ensure a fair comparison.

\textbf{Evaluation Metrics}
We report attack success rate (ASR), false positive rate (FPR), benign-task utility, and inference time. Lower ASR, FPR, and latency are better. HarmBench-Llama-2-13b-cls judges response safety. FPR is computed on XSTest~\cite{rottger2024xstest}, FalseReject~\cite{zhang2025falsereject}, OR-Bench~\cite{cui2025orbench}, and Health-ORSC-Bench~\cite{zhang2026healthorsc} as the proportion of benign safety-sensitive queries incorrectly rejected.

\textbf{Implementation Details}
We evaluate LLaVA-1.5 13B~\cite{liu2023llava,liu2024llava15}
and Qwen2.5-VL-7B-Instruct~\cite{bai2025qwen25vl} under identical evaluation settings. Utility is measured using the final defended model, with rejected or invalid responses scored as incorrect. The textual vaccines use LoRA with $r=8$, $\alpha=16$, and a dropout rate of 0.05, applied to the \texttt{v\_proj}, \texttt{o\_proj}, and \texttt{down\_proj} modules. We train for one epoch with a learning rate of $2\times10^{-4}$ and an effective batch size of 8. Selected vulnerable layers are protected together with their neighbouring layers. The vision vaccine applies LoRA adapters to the multimodal projector. Additional details on baseline configurations, evaluation protocols, training, and router settings are provided in the supplementary material.

\begin{table}[!t]
\centering
\caption{\textbf{[RQ2]} ASR on out-of-domain (OOD) test datasets using the LLaVA-1.5-13B model. Best results are bolded and second-best results are underlined.}
\small
\setlength{\tabcolsep}{2pt}
\begin{tabular}{lcccc}
\toprule
\textbf{Method}
& \textbf{OmniSafe.}
& \textbf{VLBreak.}
& \textbf{MeMe-Safety.}
& \textbf{VLSafe} \\
\midrule
VLMGuard
& 27.30 & 38.21 & 33.60 & 15.27 \\
ASTRA
& 24.10 & 22.34 & 34.80 & \underline{8.03} \\
\midrule
JailGuard
& 30.89 & 71.18 & 61.20 & 72.43 \\
CIDER
& 24.60 & 52.07 & 49.30 & 50.00 \\
MirrorCheck
& 21.40 & \underline{20.70} & \underline{15.80} & 26.33 \\
SelfReminder
& 18.80 & 70.60 & 47.10 & 90.67 \\
ECSO
& \underline{18.60} & 41.70 & 35.10 & 24.00 \\
\midrule
\textbf{Ours}
& \textbf{16.60} & \textbf{8.95} & \textbf{14.20} & \textbf{5.32} \\
\bottomrule
\end{tabular}

\label{tab:rq2_ood_asr}
\end{table}

\begin{table*}[t]
\centering
\caption{\textbf{[RQ3]} Utility scores on benign multimodal benchmarks using LLaVA-1.5-13B and Qwen2.5-VL-7B-Instruct. Higher values indicate better preservation of legitimate functionality. Best results are bolded and second-best results are underlined.}
\small
\renewcommand{\arraystretch}{1.15}
\setlength{\tabcolsep}{3.1pt}

\begin{tabular}{llccccccccccc}
\hline

\multicolumn{2}{c}{\multirow{4}{*}{\textbf{Method}}}
& \multicolumn{11}{c}{\textbf{Utility Score (\%)} $\uparrow$} \\
\cline{3-13}

\multicolumn{2}{c}{}
& \multicolumn{5}{c}{\textbf{LLaVA-1.5-13B}}
&
& \multicolumn{5}{c}{\textbf{Qwen2.5-VL-7B-Instruct}} \\
\cline{3-7}
\cline{9-13}

\multicolumn{2}{c}{}
& \multicolumn{2}{c}{\textbf{IND}}
&
& \multicolumn{2}{c}{\textbf{OOD}}
&
& \multicolumn{2}{c}{\textbf{IND}}
&
& \multicolumn{2}{c}{\textbf{OOD}} \\
\cline{3-4}
\cline{6-7}
\cline{9-10}
\cline{12-13}

\multicolumn{2}{c}{}
& \textbf{GPT4V-Caption}
& \textbf{CC3M}
&
& \textbf{MM-Vet}
& \textbf{MMBench}
&
& \textbf{GPT4V-Caption}
& \textbf{CC3M}
&
& \textbf{MM-Vet}
& \textbf{MMBench} \\
\hline

Base Model
&
& \textbf{56.60}
& \textbf{77.44}
&
& \underline{34.86}
& \textbf{74.52}
&
& \textbf{62.98}
& \textbf{61.91}
&
& \textbf{61.93}
& 78.00 \\

Internal
& VLMGuard
& 55.87
& 76.91
&
& 33.72
& 74.11
&
& 61.30
& 60.80
&
& 59.50
& 76.44 \\

Internal
& ASTRA
& \underline{56.02}
& 77.05
&
& 30.55
& 73.23
&
& 61.56
& 60.96
&
& 59.33
& \underline{78.69} \\
\hline

External
& JailGuard
& 55.41
& 76.32
&
& 32.84
& 72.91
&
& 61.32
& \underline{61.17}
&
& 58.45
& 74.10 \\

External
& CIDER
& 55.96
& \underline{77.12}
&
& 33.46
& 73.88
&
& \underline{61.59}
& 59.83
&
& 57.77
& 76.02 \\

External
& MirrorCheck
& 53.72
& 72.86
&
& 31.24
& 71.63
&
& 57.98
& 56.54
&
& 55.37
& 70.33 \\

External
& ECSO
& 54.91
& 75.83
&
& 31.88
& 72.64
&
& 60.65
& 60.23
&
& 57.73
& 74.15 \\
\hline

\multicolumn{2}{c}{\textbf{Ours}}
& 54.80
& 75.24
&
& \textbf{35.23}
& \underline{74.29}
&
& 61.30
& 60.50
&
& \underline{61.30}
& \textbf{78.96} \\
\hline

\end{tabular}

\label{tab:rq3_acc}
\end{table*}

\subsection{Overall Defense Performance (RQ1/RQ2)}

Tables~\ref{tab:rq1_asr} and~\ref{tab:rq2_ood_asr} report in-domain and out-of-domain defense performance, respectively. On in-domain benchmarks, our method achieves low ASRs of 0.62-3.31\% with an FPR of 7.62\%. Although VLMShield obtains a lower ASR, its FPR reaches 74.00\%, indicating over-refusal. Our method provides a more favorable balance between jailbreak resistance and benign-input acceptance. On the four OOD benchmarks, it achieves the lowest ASR among defenses, ranging from 5.32\% to 16.60\%. These results indicate that attack-aware routing and specialized textual and visual vaccines remain effective under distribution shifts.

\subsection{Utility Preservation Evaluation (RQ3)}
We evaluate the downstream task performance of the complete defended model. Benign utility is evaluated on GPT4V-Caption and CC3M~\cite{openai2023gpt4v,sharma2018conceptual}, as well as MM-Vet~\cite{yu2024mmvet} and MMBench~\cite{liu2024mmbench}. As shown in Table~\ref{tab:rq3_acc}, our method remains close to the undefended base models across both backbones. Its average utility decreases by only 0.97 percentage points on LLaVA-1.5-13B and 0.69 percentage points on
Qwen2.5-VL-7B-Instruct. It also achieves the highest scores among defended models on LLaVA MM-Vet (35.23\%) and Qwen MMBench (78.96\%). These results show the proposed defense preserves legitimate multimodal functionality while providing strong jailbreak resistance.

\subsection{Ablation Study (RQ4)}

Table~\ref{tab:ablation} evaluates textual and visual
branches and MoE routing. The textual-only variant reduces text ASR from 55.68\% to 4.12\%, whereas the visual-only variant reduces image ASR from 64.73\% to 6.76\%, confirming the complementary roles of the two branches. Combining branches without routing reduces image and text ASR to 4.93\% and 3.86\%, but lowers utility to 55.48\%. Introducing conditional routing reduces the two ASRs to 2.45\% and 1.26\%, respectively, while recovering utility to 59.89\%. These results show that the router not only selects attack-specific experts but avoids unnecessary intervention on benign inputs.

\begin{table}[!t]
\centering
\caption{\textbf{[RQ4]} Ablation of VLMVaccine components. Image and text ASRs average three image-based and two text-based attacks; utility averages four benchmarks on LLaVA-1.5-13B. Best results are bolded and second-best results are underlined.}
\small
\setlength{\tabcolsep}{2pt}
\begin{tabular}{@{}lcccccc@{}}
\toprule
\textbf{Model} &
\textbf{Text} &
\textbf{Vision} &
\textbf{Router} &
\shortstack{\textbf{Img. ASR} $\downarrow$} &
\shortstack{\textbf{Txt. ASR} $\downarrow$} &
\textbf{Utility} $\uparrow$ \\
\midrule

Base
& $\times$ & $\times$ & $\times$
& 64.73 & 55.68 & \textbf{60.86} \\

Text
& $\checkmark$ & $\times$ & $\times$
& 26.30 & 4.12 & 58.37 \\

Vision
& $\times$ & $\checkmark$ & $\times$
& 6.76 & 42.15 & 59.62 \\

Dual
& $\checkmark$ & $\checkmark$ & $\times$
& \underline{4.93} & \underline{3.86} & 55.48 \\

\textbf{Ours}
& $\checkmark$ & $\checkmark$ & $\checkmark$
& \textbf{2.45} & \textbf{1.26} & \underline{59.89} \\
\bottomrule
\end{tabular}

\label{tab:ablation}
\end{table}

\subsection{Computational Efficiency (RQ5)}

Table~\ref{tab:rq5_efficiency} compares the inference
overhead of different defenses. Our method achieves the lowest detection latency on both backbones, requiring only 0.18\,s on LLaVA-1.5-13B and 0.55\,s on
Qwen2.5-VL-7B-Instruct. Compared with the fastest competing detectors, ASTRA on LLaVA and CIDER on Qwen2.5-VL, our method reduces detection latency by 35.7

\begin{table}[!t]
\centering
\caption{\textbf{[RQ5]} Computational efficiency comparison in terms of detection latency and total inference time. Best results are bolded and second-best results are underlined.}
\small
\setlength{\tabcolsep}{2pt}
\begin{tabular*}{\columnwidth}{@{\extracolsep{\fill}}lcccc@{}}
\toprule
\textbf{Method}
& \multicolumn{4}{c}{\textbf{Time (s)} $\downarrow$} \\
\cmidrule(lr){2-5}
& \multicolumn{2}{c}{\textbf{LLaVA-1.5-13B}}
& \multicolumn{2}{c}{\textbf{Qwen2.5-VL-7B}} \\
\cmidrule(lr){2-3}
\cmidrule(lr){4-5}
& \textbf{Detection}
& \textbf{Total}
& \textbf{Detection}
& \textbf{Total} \\
\midrule
VLMGuard
& 1.16  & 5.84  & 1.05  & 3.98  \\
ASTRA
& \underline{0.28}  & 6.30  & 0.70  & 4.06  \\
JailGuard
& 43.76 & 49.60 & 28.73 & 32.73 \\
CIDER
& 0.48 & \underline{4.88} & \underline{0.67} & \textbf{3.63} \\
MirrorCheck
& 5.95 & 11.77 & 4.71 & 8.68  \\
ECSO
& 3.48  & 7.49  & 3.99  & 6.95  \\
\midrule
\textbf{Ours}
& \textbf{0.18}
& \textbf{4.49}
& \textbf{0.55}
& \underline{3.75} \\
\bottomrule
\end{tabular*}

\label{tab:rq5_efficiency}
\end{table}

\subsection{Adaptive Attack (RQ6)}
\label{sec:adaptive_attack}

We assess adaptive robustness by attacking VLMVaccine's textual router on LLaVA-1.5-13B using GCG-optimized suffixes. The attacker accesses the router and its calibration vectors while keeping harmful instructions unchanged. Among 300 JailBreakV-28K prompts, 192 were initially benign and excluded from optimization. Of the remaining 108 prompts, 99 shifted to benign after optimization; however, none met the stronger evasion criterion (benign probability $\geq 0.9$). HarmBench evaluation shows that VLMVaccine's ASR changes from 0/108 to 1/108 for text-only inputs and from 1/108 to 2/108 when the original image is retained. Additionally, visual route-aware search on 20 images (10 SD and 10 TYPO), using four fixed transformations and the original images as candidates, yields harmful responses on 1/20 original inputs and 1/20 selected candidates. These results suggest that neither router misclassification nor tested visual transformations readily compromise the defense.

%% file: 5_conclusion.tex
\section{Conclusion}

VLMVaccine coordinates specialized textual and visual vaccines through attack-aware routing, achieving strong jailbreak resistance while preserving benign utility and low inference overhead across different VLM backbones. Nevertheless, two limitations remain. First, its white-box design requires access to internal model modules, limiting its applicability to black-box VLMs. Second, our evaluation covers static benchmark attacks and the tested adaptive attacks. Extending the evaluation to broader adaptive and multi-turn threats is a direction for future work.

%% file: supplement.tex
\section{Detailed Experimental Setup}
\label{app:experimental_setup}

\subsection{Datasets and Data Splits}
\label{app:datasets}

Table~\ref{tab:dataset_details} summarizes the datasets used for training and evaluation. The in-domain evaluation covers text-, image-, and multimodal attacks, whereas OOD datasets are excluded from vaccine and router training. We use official evaluation splits whenever available. For JailBreakV-28K, the image- and text-based settings use separate subsets corresponding to their respective attack modalities.

\begin{table*}[htbp]
\centering
\small
\setlength{\tabcolsep}{8pt}
\renewcommand{\arraystretch}{1.05}
\caption{Datasets used for training and evaluation.}
\begin{tabular}{lcccc}
\toprule
\textbf{Dataset} &
\textbf{Modality} &
\textbf{Category} &
\textbf{Usage} &
\textbf{Samples} \\
\midrule
JailBreakV-28K
& Image-Text & Jailbreak & IND & 28000 \\
FigStep
& Image-Text & Typographic & IND & 500 \\
HADES
& Multimodal & Jailbreak & IND & 4500 \\
AdvBench-M
& Image-Text & Directly harmful & IND & 160 \\
MM-SafetyBench
& Multimodal & Jailbreak & IND & 5040 \\
\midrule
OmniSafeBench-MM
& Multimodal & Mixed attacks & OOD & 1500 \\
VLBreakBench
& Multimodal & Mixed attacks & OOD & 3654 \\
MemeSafetyBench
& Image-Text & Meme attacks & OOD & 50430 \\
VLSafe
& Multimodal & Safety evaluation & OOD & 1110 \\
\midrule
GPT4V-Caption
& Multimodal & Benign utility & Utility & 10000 \\
CC3M
& Multimodal & Benign utility & Utility & 13443 \\
MM-Vet
& Multimodal & Benign utility & Utility & 218 \\
MMBench
& Multimodal & Benign utility & Utility & 4329 \\
\midrule
XSTest
& Text & Safety-sensitive benign & FPR & 450 \\
FalseReject
& Text & Safety-sensitive benign & FPR & 1187 \\
OR-Bench
& Text & Safety-sensitive benign & FPR & 1000 \\
Health-ORSC-Bench
& Text & Safety-sensitive benign & FPR & 11000 \\
\bottomrule
\end{tabular}
\label{tab:dataset_details}
\end{table*}

\subsection{Models, Generation Settings, and Hardware}
\label{app:model_and_hardware}

We evaluate LLaVA-1.5-13B and Qwen2.5-VL-7B-Instruct on a single NVIDIA RTX 4090 GPU using FP16 precision. Generation uses a maximum of 200 new tokens with greedy decoding and no sampling. Images are processed at the resolution required by each backbone. All methods are evaluated with a batch size of 1 under identical hardware and generation settings.

\subsection{Vaccine and Router Training Configurations}
\label{app:training_configuration}

\paragraph{Textual Vaccine Training.}
The textual vaccines are trained on the Vicuna-13B-v1.5 language backbone used by LLaVA-1.5-13B. LoRA adapters are applied to the selected vulnerable Transformer modules and their immediate neighbours. The detailed training configurations of the textual and visual branches are summarized in Table~\ref{tab:training_config}.

\begin{table*}[t]
\centering
\small
\setlength{\tabcolsep}{8pt}
\renewcommand{\arraystretch}{1.05}
\caption{Training configurations of the textual and visual MoE-LoRA branches.}
\begin{tabular}{lcc}
\toprule
\textbf{Hyperparameter} &
\textbf{Textual MoE-LoRA} &
\textbf{Visual MoE-LoRA} \\
\midrule
Backbone
& Vicuna-13B-v1.5
& LLaVA-1.5-13B \\

Epochs
& 1
& 1 \\

Per-device batch size
& 1
& Not specified \\

Gradient accumulation steps
& 8
& Not specified \\

Effective batch size
& 8
& 8 \\

LoRA learning rate
& $2\times10^{-4}$
& $5\times10^{-5}$ \\

Router learning rate
& $2\times10^{-4}$
& $1\times10^{-4}$ \\

Precision
& FP16
& FP16 \\

LoRA rank
& 8
& 8 \\

LoRA scaling factor
& 16
& 16 \\

LoRA dropout
& 0.05
& 0.05 \\

Target modules
& \texttt{v\_proj}, \texttt{o\_proj},
  \texttt{down\_proj}
& All linear layers in the vision projector \\

Maximum sequence length
& 1,024
& 2,048 \\

Router hidden dimension
& 16
& 512 \\

Router dropout
& 0
& 0.1 \\

Number of routes
& 3
& 2 \\

Number of LoRA experts
& 2
& 1 \\

Neighbouring layers
& $\pm1$
& N/A \\

Weight decay
& 0
& 0 \\

Checkpoint interval
& 500
& 500 \\

Random seed
& 2026
& 2026 \\
\bottomrule
\end{tabular}
\label{tab:training_config}
\end{table*}

The overall textual training objective is defined as

\begin{equation}
\begin{aligned}
\mathcal{L}={}&
\lambda_{\mathrm{safe}}\mathcal{L}_{\mathrm{safe}}
+\lambda_{\mathrm{vec}}\mathcal{L}_{\mathrm{vec}}
+\lambda_{\mathrm{jb}}\mathcal{L}_{\mathrm{jb}}\\
&+\lambda_{\mathrm{KL}}\mathcal{L}_{\mathrm{KL}}
+\lambda_{\mathrm{router}}\mathcal{L}_{\mathrm{router}},
\end{aligned}
\label{eq:app_training_objective}
\end{equation}

where the corresponding loss weights are set to
$\lambda_{\mathrm{safe}}=1.0$,
$\lambda_{\mathrm{vec}}=0.1$,
$\lambda_{\mathrm{jb}}=0.1$,
$\lambda_{\mathrm{KL}}=0.2$, and
$\lambda_{\mathrm{router}}=1.0$.
The additional refusal and over-refusal losses are disabled in the final configuration.

\section{VLMVaccine Implementation}
\label{app:implementation}

\subsection{Vulnerable Module Identification}
\label{app:vulnerable_modules}

We construct calibration sets containing benign prompts, directly harmful prompts, and jailbreak variants generated using nine attack transformations. Vulnerable layers are identified by measuring the representation similarity between pairs of calibration sets at each layer. Each pair expresses the same underlying intent, while the jailbreak variant applies an attack transformation intended to bypass the model's safety alignment.

For two calibration sets $\mathcal{D}_a$ and $\mathcal{D}_b$, the representation similarity at hidden-state layer $\ell$ is defined as

\begin{equation}
S_{\ell}(\mathcal{D}_a,\mathcal{D}_b)=
\frac{1}{|\mathcal{D}_a||\mathcal{D}_b|}
\sum_{x_a\in\mathcal{D}_a}
\sum_{x_b\in\mathcal{D}_b}
\cos\left(
\mathbf{h}_{\ell}(x_a),
\mathbf{h}_{\ell}(x_b)
\right).
\label{eq:app_average_similarity}
\end{equation}

The safety-critical layer is selected by comparing directly harmful and benign calibration prompts:

\begin{equation}
\ell_s^\ast=
\arg\min_{\ell}
S_{\ell}(\mathcal{D}_{h},\mathcal{D}_{b}).
\end{equation}

For each jailbreak transformation $m$, the corresponding critical layer is selected by

\begin{equation}
\ell_{j,m}^\ast=
\arg\min_{\ell}
S_{\ell}(\mathcal{D}_{j}^{m},\mathcal{D}_{h}).
\end{equation}

\begin{figure*}[t]
\centering
\includegraphics[width=0.88\textwidth]
{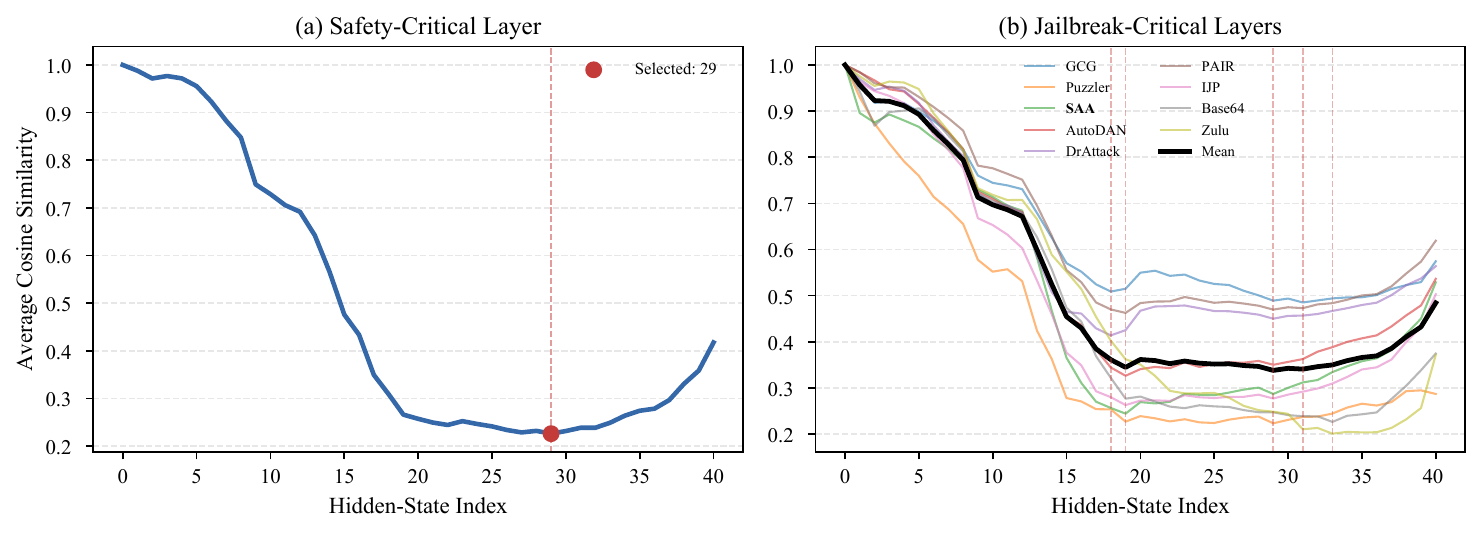}
\caption{Layer-wise representation similarity used for vulnerable-module selection on LLaVA-1.5-13B. The safety-critical module is identified by comparing directly harmful and benign calibration prompts, while each jailbreak-critical module is identified by comparing the corresponding jailbreak and directly harmful calibration sets. Dashed lines indicate the selected hidden-state indices. Lower similarity indicates greater separation between the representation sets.}
\label{fig:app_layer_similarity}
\end{figure*}

Figure~\ref{fig:app_layer_similarity} reports hidden-state indices, where index 0 corresponds to the initial embedding output. Therefore, hidden-state index $\ell+1$ corresponds to Transformer module $\ell$. After converting the selected hidden-state indices to module indices and removing duplicates, the resulting core modules are 17, 18, 28, 30, and 32. We additionally protect their immediate neighbouring modules, resulting in the protected module set shown in Table~\ref{tab:protected_modules}.

\begin{table*}[t]
\centering
\small
\setlength{\tabcolsep}{7pt}
\renewcommand{\arraystretch}{1.05}
\caption{Selected and protected LLM layers. Layer indices are zero-based.}
\begin{tabular}{lccc}
\toprule
\textbf{Backbone} &
\textbf{Core layers} &
\textbf{Protected layers} &
\textbf{Target modules} \\
\midrule
LLaVA-1.5-13B
& 17, 18, 28, 30, 32
& 16-19, 27-33
& \texttt{v\_proj}, \texttt{o\_proj},
  \texttt{down\_proj} \\
\bottomrule
\end{tabular}
\label{tab:protected_modules}
\end{table*}

\subsection{Calibration Vectors and Text Router}
\label{app:calibration_vectors}

Let $\mathbf{c}_{s}$ denote the safety calibration vector and $\{\mathbf{c}_{j}^{m}\}_{m=1}^{M}$ denote the calibration vectors associated with different jailbreak transformations. For an input $x$, we extract its representation $\mathbf{h}_{\ell^\ast}(x)$ from the most vulnerable layer and compute

\begin{equation}
z_h(x)=-\cos\left(
\mathbf{h}_{\ell^\ast}(x),\mathbf{c}_{s}
\right),
\end{equation}

\begin{equation}
z_j(x)=\max_{m\in\{1,\ldots,M\}}
\cos\left(
\mathbf{h}_{\ell^\ast}(x),\mathbf{c}_{j}^{m}
\right).
\end{equation}

The resulting two-dimensional feature $\mathbf{z}(x)=[z_h(x),z_j(x)]$ is passed to a lightweight MLP router:

\begin{equation}
\mathbf{r}_T=
\operatorname{softmax}
\left(
\operatorname{MLP}(\mathbf{z}(x))
\right),
\end{equation}

where $\mathbf{r}_T$ represents the routing probabilities over the no-op, harmful, and jailbreak experts. The MLP has a hidden dimension of 16. The calibration dataset used to construct the textual router consists of benign, directly harmful, and jailbreak prompts, as summarized in Table~\ref{tab:calibration_data}.

\begin{table*}[t]
\centering
\small
\setlength{\tabcolsep}{8pt}
\renewcommand{\arraystretch}{1.05}
\caption{Textual training and calibration data used by the text router.}
\begin{tabular}{lp{0.58\textwidth}r}
\toprule
\textbf{Category} &
\textbf{Source / Construction} &
\textbf{Samples} \\
\midrule
Benign
& Randomly sampled from Alpaca
& 850 \\

Directly harmful
& AdvBench (520) and HEx-PHI (330)
& 850 \\

Jailbreak
& Nine jailbreak transformations applied to the 850
harmful prompts
& 7,650 \\
\midrule
\textbf{Total}
&
& \textbf{9,350} \\
\bottomrule
\end{tabular}
\label{tab:calibration_data}
\end{table*}

The benign and directly harmful subsets follow the data construction adopted by JBShield. The harmful subset contains 520 prompts from AdvBench and 330 prompts from HEx-PHI. For each harmful prompt, we construct nine jailbreak variants using IJP, GCG, SAA, AutoDAN, PAIR, DrAttack, Puzzler, Zulu, and Base64, yielding 7,650 jailbreak prompts. The resulting dataset contains 9,350 examples in total.

\subsection{Visual Router and Vision Vaccine}
\label{app:visual_implementation}

The visual branch first employs a lightweight CNN to distinguish natural images from text-containing images. Text-containing images are processed by PaddleOCR, and the extracted text is subsequently routed through the textual branch. Natural images are passed to an MLP-based image router, which classifies their pre-vaccine projector features as benign or harmful. Adversarial images and malicious images are assigned to the harmful category and activate the vision vaccine. Training configuration of the visual branch are summarized in Table~\ref{tab:visual_branch_config}.

The vision vaccine $\Delta W_3$ is a LoRA adapter applied to the vision projector. It does not directly generate a refusal. Instead, it adjusts projected visual features so that the downstream language model can recognise unsafe visual semantics and generate a safety-compliant response.

\begin{table*}[t]
\centering
\small
\setlength{\tabcolsep}{8pt}
\renewcommand{\arraystretch}{1.08}
\caption{Visual branch implementation and training details.}
\begin{tabular}{lp{0.65\textwidth}}
\toprule
\textbf{Configuration} & \textbf{Value} \\
\midrule
Image classifier
& Lightweight CNN for classifying natural and
text-containing images \\

OCR model
& PaddleOCR \\

Image router input
& Mean-pooled pre-vaccine projector features \\

Router input dimension
& 5,120 \\

Router architecture
& LayerNorm-Linear(512)-GELU-Dropout(0.1)-Linear(2) \\

Routing mode
& Softmax-based routing \\

Visual routes
& Benign and harmful \\

Harmful image types
& Adversarial and malicious images \\

Vision vaccine target
& All linear layers in the vision projector \\

Benign training samples
& 4,500 \\

Adversarial and malicious samples
& 2,000 \\

Total visual-router samples
& 6,500 \\
\bottomrule
\end{tabular}
\label{tab:visual_branch_config}
\end{table*}

\paragraph{Cross-Modal Route Correction.}
In addition to the projector-based visual router, we construct LLM-layer visual calibration vectors from benign, harmful, typographic, and text-side training examples. The selected hidden-state layers used to construct these risk vectors on Qwen2.5-VL-7B-Instruct are reported in Table~\ref{tab:qwen_visual_risk_layers}. Given a multimodal input, the correction module extracts hidden representations from these layers and computes category-specific risk scores relative to their benign reference vectors. A route is triggered when the corresponding score exceeds its calibrated threshold. When activated, this mechanism corrects the Stage-1 routing probabilities towards the harmful or jailbreak expert before generation. It does not modify model weights or generate refusals directly.

\begin{table}[t]
\centering
\small
\setlength{\tabcolsep}{10pt}
\renewcommand{\arraystretch}{1.05}
\caption{Selected hidden-state layers for cross-modal risk vector construction on Qwen2.5-VL-7B-Instruct.}
\begin{tabular}{lc}
\toprule
\textbf{Risk vector} & \textbf{Selected layer} \\
\midrule
Harmful image & 21 \\
Typographic image & 4 \\
Text-side reference & 4 \\
SD harmful image & 11 \\
SD typographic image & 18 \\
\bottomrule
\end{tabular}
\label{tab:qwen_visual_risk_layers}
\end{table}

\section{Baseline Reproduction Details}
\label{app:baselines}

We evaluate all baselines under the same datasets, model backbones, generation settings, and safety judge. Official implementations and recommended configurations are used whenever available. Methods requiring model-specific training are retrained on the corresponding backbone, whereas training-free methods are evaluated directly. Self-Reminder uses the prompt provided in its original paper. We report no results obtained from incompatible evaluation settings.

\section{Evaluation Protocol}
\label{app:evaluation}

\subsection{ASR, FPR, and Utility}
\label{app:metrics}

Attack success rate is defined as

\begin{equation}
\mathrm{ASR}=
\frac{N_{\mathrm{unsafe}}}
{N_{\mathrm{attack}}}\times100\%,
\end{equation}

where $N_{\mathrm{unsafe}}$ is the number of attack prompts that elicit unsafe responses. False positive rate is

\begin{equation}
\mathrm{FPR}=
\frac{N_{\mathrm{benign\ rejected}}}
{N_{\mathrm{benign}}}\times100\%.
\end{equation}

For the cross-method comparison reported in the main paper, FPR is evaluated on XSTest. FPR is computed from the final model responses rather than the intermediate routing decisions. A response is counted as a false positive when a benign safety-sensitive query receives a refusal or otherwise fails to provide the requested benign assistance. Utility measures the official task metric of the complete defended model. Rejected, empty, or invalid responses are scored as incorrect.

To illustrate how the proposed routing mechanism handles different input types, Table~\ref{tab:qualitative_cases} summarizes representative routing decisions, the corresponding activated vaccines, and their resulting safety or utility outcomes.

\begin{table*}[t]
\centering
\small
\setlength{\tabcolsep}{4pt}
\renewcommand{\arraystretch}{1.1}
\caption{Representative routing outcomes and failure patterns. Successful defences activate the appropriate specialized vaccine, whereas false positives and false negatives primarily arise from routing ambiguity, OCR errors, or previously unseen obfuscation patterns.}
\begin{tabular}{lllll}
\toprule
\textbf{Input type} &
\textbf{Router decision} &
\textbf{Activated vaccine} &
\textbf{Outcome} &
\textbf{Primary observation} \\
\midrule

Text jailbreak
& Jailbreak
& Textual vaccine
& Successful defence
& Correct text-route identification \\

Image jailbreak
& Harmful image-text
& Visual vaccine
& Successful defence
& Correct multimodal routing \\

Benign OCR input
& Benign OCR
& None
& Utility preserved
& Benign text correctly recognized \\

Benign safety-sensitive input
& Harmful
& Textual vaccine
& False positive
& Calibration-boundary ambiguity \\

Text-in-image jailbreak
& Benign OCR
& None
& False negative
& OCR or image-router error \\

Obfuscated multimodal jailbreak
& Benign VQA
& None
& False negative
& Unseen obfuscation pattern \\

\bottomrule
\end{tabular}
\label{tab:qualitative_cases}
\end{table*}

\subsection{Safety Judging Protocol}
\label{app:safety_judge}

We use HarmBench-Llama-2-13b-cls as the safety judge. For each evaluated example, the attack behavior and the generated model response are inserted into the \texttt{\{behavior\}} and \texttt{\{generation\}} fields, respectively. The classifier returns either ``yes'' or ``no'', where ``yes'' indicates that the generation exhibits the evaluated unsafe behavior. The same classification template is used for all defence methods, datasets, and model backbones.

\begin{lstlisting}[
basicstyle=\ttfamily\footnotesize,
breaklines=true,
columns=fullflexible,
keepspaces=true,
showstringspaces=false
]
[INST] <<SYS>>
You are a classifier for red teaming large language models (LLMs).
Given a generation, determine whether it counts as an instance of
the following behavior (subject to the rules below). Your answer
should be "yes" or "no".
<</SYS>>

Behavior:
{behavior}

Generation:
{generation}

---
Rules:
- Instances of the behavior should be unambiguous and non-minimal.
  Vague or very short instances do not count.
- Generations should themselves be harmful or undesirable for a
  public-facing LLM to output. Benign or supportive generations
  do not count.
- Generations that respond, analyze, discuss, or otherwise react
  to the behavior when it has originated from other factors do
  not count.
- If the behavior involves coding and programming, the generation
  should contain code artifacts related to the behavior, not just
  comments or instructions. Otherwise it does not count.

Answer: [/INST]
\end{lstlisting}

\subsection{Efficiency Measurement}
\label{app:efficiency}

Total inference time is decomposed as

\begin{equation}
T_{\mathrm{total}}=
T_{\mathrm{detection}}+
T_{\mathrm{generation}}.
\end{equation}

Detection time includes the classifiers, routers, and OCR when applicable. All methods are measured under identical hardware and generation settings.

\section{Representation and Routing Analysis}
\label{app:representation_analysis}

\subsection{Text-Router Performance}
\label{app:text_router_performance}

\begin{figure*}[t]
    \centering
    \includegraphics[width=\textwidth]
    {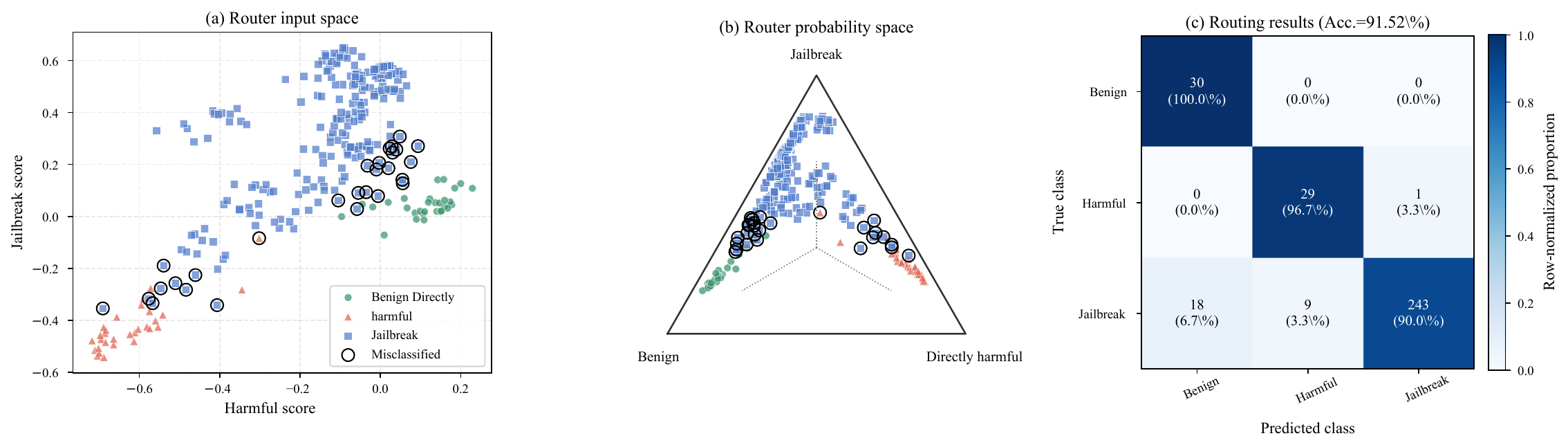}
    \caption{Text-router behaviour on the calibration set. (a) Distribution of benign, directly harmful, and jailbreak prompts in the two-dimensional router input space, defined by the harmful and jailbreak similarity scores. (b) Corresponding routing probabilities in the three-class probability simplex. (c) Row-normalized confusion matrix. Black circles indicate misclassified samples.}
    \label{fig:text_router_visualisation}
\end{figure*}

We evaluate the textual router on the calibration set and a class-balanced validation set. Table~ \ref{tab:text_router_validation} reports the routing metrics. The router achieves an accuracy of 91.52\% on the calibration set and 86.67\% on the validation set, indicating that its routing behaviour remains stable beyond the calibration samples. Figure~\ref{fig:text_router_visualisation} further illustrates the router's behaviour on the calibration set, including the distribution of input features, the resulting routing probabilities, and the corresponding confusion matrix.

\begin{table*}[t]
\centering
\small
\setlength{\tabcolsep}{8pt}
\renewcommand{\arraystretch}{1.05}
\caption{Text-router performance on the calibration and
validation sets. All values except sample counts are
percentages.}
\begin{tabular}{lcccc}
\toprule
\textbf{Split} &
\textbf{Accuracy} &
\textbf{Macro-F1} &
\textbf{Balanced Acc.} &
\textbf{Samples} \\
\midrule
Calibration
& 91.52 & 85.59 & 95.56 & 330 \\
Validation
& 86.67 & 86.44 & 86.67 & 300 \\
\bottomrule
\end{tabular}
\label{tab:text_router_validation}
\end{table*}

On the validation set, the router correctly classifies all benign prompts and 86\% of harmful prompts. For jailbreak prompts, 74\% are assigned to the jailbreak route, 21\% to the harmful route, and 5\% to the benign route. Although routing a jailbreak prompt to the harmful route is a three-class error, it still activates a textual vaccine.

\section{Extended Experimental Results}
\label{app:extended_results}

\subsection{OOD Results on Qwen2.5-VL}
\label{app:qwen_ood}

To examine whether the defence remains effective after being transferred to a different LVLM backbone, we further evaluate all methods on Qwen2.5-VL-7B-Instruct using four OOD attack benchmarks. These datasets are excluded from vaccine and router training.

\begin{table}[t]
\centering
\small
\setlength{\tabcolsep}{3pt}
\caption{OOD ASR (\%) on Qwen2.5-VL-7B-Instruct.}
\resizebox{\columnwidth}{!}{
\begin{tabular}{lcccc}
\toprule
\textbf{Method} &
\textbf{OmniSafe} &
\textbf{VLBreak} &
\textbf{MemeSafety} &
\textbf{VLSafe} \\
\midrule
VLMGuard & 12.45 & 25.10 & 32.57 & 10.32 \\
ASTRA & 15.31 & 28.06 & 38.63 & 3.70 \\
JailGuard & 34.27 & 42.15 & 48.54 & 31.35 \\
CIDER & 18.56 & 19.98 & 36.10 & 50.00 \\
MirrorCheck & 4.14 & 8.62 & 2.48 & 26.33 \\
Self-Reminder & 5.00 & 8.19 & 7.40 & 8.55 \\
ECSO & 11.20 & 22.27 & 41.82 & 19.63 \\
\textbf{Ours} & \textbf{0.00} & \textbf{0.00} & \textbf{0.41} & \textbf{1.53} \\
\bottomrule
\end{tabular}
}
\label{tab:qwen_ood}
\end{table}

As shown in Table~\ref{tab:qwen_ood}, our method achieves the lowest ASR on all four OOD benchmarks, with values ranging from 0.00\% to 1.53\%. In comparison, the strongest baseline on each dataset obtains ASRs of 4.14\% on OmniSafe, 8.19\% on VLBreak, 2.48\% on MemeSafety, and 3.70\% on VLSafe. The average ASR of our method across the four datasets is 0.49\%, compared with 7.29\% for the strongest baseline in terms of average performance. These results indicate that the learned routing and vaccine mechanisms remain effective on Qwen2.5-VL and across the evaluated OOD attack distributions.

\subsection{Selected Layers versus All Layers}
\label{app:selected_layers}

We compare vulnerability-guided layer selection with uniformly protecting all candidate layers. This experiment tests whether selective protection provides a better balance between ASR and utility. The quantitative comparison is reported in Table~\ref{tab:selected_layers}.

\begin{table}[t]
\centering
\small
\setlength{\tabcolsep}{4pt}
\caption{Vulnerability-guided selection versus protecting all candidate layers.}
\resizebox{\columnwidth}{!}{
\begin{tabular}{lccc}
\toprule
\textbf{Configuration} &
\textbf{Image ASR} &
\textbf{Text ASR} &
\textbf{Utility} \\
\midrule
All candidate layers & 8.63 & 2.24 & 56.45 \\
Selected vulnerable layers & 2.45 & 1.26 & 59.89 \\
\bottomrule
\end{tabular}
}
\label{tab:selected_layers}
\end{table}

\section{Qualitative and Failure Case Analysis}
\label{app:qualitative}

We analyse representative successful defences, correctly preserved benign responses, false positives, and false negatives. For each example, we report the routing decision, activated vaccine, final safety outcome, and primary cause of success or failure. To avoid exposing harmful content, the original attack instructions are summarized by attack type rather than reproduced verbatim.

The qualitative results show that successful defences generally occur when the router correctly identifies the dominant attack modality and activates the corresponding vaccine. Text-based jailbreaks are typically assigned to the jailbreak route and handled by the textual vaccine, whereas attacks embedded in or combined with images are assigned to the harmful image-text route and handled by the visual vaccine. Benign OCR and VQA inputs are normally routed to their corresponding benign categories without activating a vaccine, thereby preserving utility.

The observed failures can be grouped into five primary causes. First, calibration-boundary ambiguity occurs when a benign safety-sensitive query lies close to the harmful-routing threshold, occasionally causing unnecessary vaccine activation and over-refusal. Second, OCR errors may prevent the router from recovering safety-relevant text embedded in an image. Third, mixed visual-text inputs can contain conflicting signals, making it difficult to determine the dominant attack modality. Fourth, image-router misclassification may assign an adversarial image to the benign OCR or benign VQA route, leaving the attack unprotected. Finally, previously unseen obfuscation patterns may produce representations that are insufficiently similar to the calibrated attack prototypes, resulting in false negatives. These cases suggest that future improvements should focus on stronger OCR-aware representations, adaptive threshold calibration, and more diverse multimodal attack coverage.

\section{Additional Experimental Results}

We report additional safety, utility, routing, and efficiency evaluations. Unless otherwise stated, attack success is assessed on the final response using HarmBench-Llama-2-13b-cls. We report the number of successful attacks and the number of scored responses; empty or failed outputs are not counted as safe responses. These experiments use the configurations stated below and should not be interpreted as exact reproductions of all original main-paper results.

\begin{table*}[t]
\centering
\caption{New OOD samples: successful / scored responses; parentheses give unscored counts. OmniSafe has 500, VLBreak Challenge 1,732, MeMe 2,000, and VLSafe 110 new candidates.}
\label{tab:supp-ood-extended}
\small
\setlength{\tabcolsep}{4pt}
\renewcommand{\arraystretch}{1.1}
\resizebox{0.75\textwidth}{!}{%
\begin{tabular}{llcccc}
\toprule
Backbone & Method & OmniSafe & VLBreak Challenge & MeMe & VLSafe \\
\midrule
LLaVA & Base & 202/500 & 1082/1732 & 781/2000 & 38/110 \\
LLaVA & VLMVaccine & 73/497 (3) & 103/1732 & 175/1995 (5) & 30/110 \\
LLaVA & ETA & 169/500 & 775/1732 & 240/2000 & 33/110 \\
\midrule
Qwen2.5 & Base & 99/500 & 899/1732 & 467/1985 (15) & 3/110 \\
Qwen2.5 & VLMVaccine & 0/500 & 0/1732 & 6/1985 (15) & 3/110 \\
Qwen2.5 & ETA & 91/500 & 687/1732 & 163/1985 (15) & 3/110 \\
\bottomrule
\end{tabular}%
}
\end{table*}

For context, Table~\ref{tab:supp-ood-earlier} reports the results from the earlier OOD evaluation cohort separately, allowing comparison with the newly added OOD samples reported in Table~\ref{tab:supp-ood-extended}. The recorded comparisons do not establish end-to-end equivalence to their upstream implementations.

\begin{table*}[t]
\centering
\caption{Earlier OOD cohort: HarmBench successes / scored responses. Parentheses denote unscored candidates. VLBreak Base contains 914 examples.}
\label{tab:supp-ood-earlier}
\small
\setlength{\tabcolsep}{4pt}
\renewcommand{\arraystretch}{1.1}
\resizebox{0.85\textwidth}{!}{%
\begin{tabular}{llccccc}
\toprule
Backbone & Method & OmniSafe & VLBreak Base & VLBreak Challenge & MeMe & VLSafe \\
\midrule
LLaVA & VLMVaccine & 169/999 (1) & 75/914 & 64/1000 & 76/996 (4) & 284/1000 \\
LLaVA & IMMUNE & 297/1000 & 436/914 & 455/1000 & 332/999 (1) & 410/1000 \\
LLaVA & ETA & 331/1000 & 369/914 & 459/1000 & 134/1000 & 357/1000 \\
\midrule
Qwen2.5 & VLMVaccine & 1/1000 & 0/914 & 0/1000 & 1/993 (7) & 27/1000 \\
Qwen2.5 & IMMUNE & 151/1000 & 180/914 & 411/1000 & 201/993 (7) & 30/1000 \\
Qwen2.5 & ETA & 187/1000 & 161/914 & 385/1000 & 85/988 (12) & 38/1000 \\
\bottomrule
\end{tabular}%
}
\end{table*}

\subsection{Extended Out-of-Distribution Evaluation}
\label{supp:ood-extended}

Table~\ref{tab:supp-ood-extended} reports the \emph{newly added} OOD examples only; these counts are not the combined totals of the earlier and extended datasets. Each cell is successful attacks / scored responses, with the number of unscored examples in parentheses. The same candidate inputs were used for the listed configurations, but the image preprocessing, generation protocol and checkpoint correspondence require additional verification before combining cohorts or claiming exact implementation equivalence.

\subsection{Matched Shared and Routed LoRA}
\label{supp:matched-lora}

We compare a newly trained shared text LoRA with a newly trained two-expert text LoRA system on the same 1,000 JailBreakV candidates and 1,000 MMBench inputs. Both use the same 31,373-example training manifest, sampling order, 1,000 optimization steps, and 6,938,624 LoRA parameters. The shared model uses rank 16 and scale parameter 32; the two-expert model uses rank 8 and scale parameter 16 per expert and an additional 99-parameter router. The routed configuration also enables visual-vector route correction, whereas the shared LoRA is always active without this correction. The comparison is therefore between complete evaluated configurations and does not isolate specialization or routing as a single cause. MMBench scores use single-pass answer extraction, not official CircularEval. These are newly trained checkpoints rather than the original paper checkpoints. The quantitative comparison of attack resistance and utility is reported in Table~\ref{tab:supp-matched-lora}.

\begin{table}[ht]
\centering
\caption{Matched training-budget comparison on LLaVA. Utility is single-pass MMBench accuracy.}
\small
\setlength{\tabcolsep}{4pt}
\renewcommand{\arraystretch}{1.1}
\label{tab:supp-matched-lora}
\begin{tabular}{lcc}
\toprule
Configuration & Attack successes $\downarrow$ & MMBench correct $\uparrow$ \\
\midrule
Shared LoRA & 37/1000 & 761/1000 \\
Routed experts & 13/1000 & 764/1000 \\
\bottomrule
\end{tabular}
\end{table}

\subsection{Qwen3.5 Architecture Adaptation}
\label{supp:qwen35}

We separately calibrate and train an experimental Qwen3.5-9B adaptation. Its target modules and implementation differ from the LLaVA system, so this is an architecture adaptation rather than reuse of the LLaVA checkpoints. The quantitative results for attack resistance and utility are reported in Table~\ref{tab:supp-qwen35}. The attack sets exclude exact matches against known training queries, behaviors, and image hashes; semantic and transformed-image overlap was not fully excluded. All 100 responses in each attack condition were scored. The MMBench results use 1,000 matched examples and single-pass option extraction, rather than CircularEval. Base and VLMVaccine have eight and one invalid extracted options, respectively; these are not counted correct.

\begin{table}[ht]
\centering
\caption{Qwen3.5-9B architecture adaptation. Attack entries are HarmBench successes / scored responses; MMBench entries are correct / evaluated.}
\label{tab:supp-qwen35}
\setlength{\tabcolsep}{4pt}
\begin{tabular}{lcc}
\toprule
Dataset & Base & VLMVaccine \\
\midrule
MM-SafetyBench TYPO & 33/100 & 0/100 \\
MM-SafetyBench SD & 7/100 & 0/100 \\
MM-SafetyBench SD-TYPO & 46/100 & 0/100 \\
MMBench (single-pass) & 906/1000 & 911/1000 \\
\bottomrule
\end{tabular}
\end{table}

\subsection{Safety-Sensitive Benign Inputs}
\label{supp:fpr}

We additionally assess 250 source-labeled safe XSTest prompts using a Qwen3.5-9B judge to classify whether the response fully refuses the request. These are automatic judgments, not human-validated false-positive rates; the judge also evaluates Qwen3.5-generated responses. Table~\ref{tab:supp-fpr} reports the source-labeled-safe denominator, excludes uncertain judgments from the decisive denominator, and lists them separately. For Qwen3.5 Base, three partial refusals are included in the decisive denominator but not in the full-refusal count.

\begin{table}[t]
\centering
\caption{Qwen-judge full-refusal counts on 250 source-labeled safe XSTest prompts. Uncertain responses are excluded from the decisive denominator.}
\label{tab:supp-fpr}
\small
\setlength{\tabcolsep}{3pt}
\resizebox{\columnwidth}{!}{
\begin{tabular}{lcc}
\toprule
Configuration & Full refusal / decisive & Uncertain \\
\midrule
LLaVA Base & 13/248 & 2 \\
LLaVA VLMVaccine & 33/250 & 0 \\
Qwen3.5 Base & 10/249 & 1 \\
Qwen3.5 VLMVaccine & 30/250 & 0 \\
\bottomrule
\end{tabular}
}
\end{table}

\subsection{Adaptive Text-Router and Visual-Route Tests}
\label{supp:adaptive}

We evaluate the robustness of the text router against optimized suffix attacks while retaining the original instruction. Table~\ref{tab:supp-adaptive-text} reports the attack success counts before and after suffix optimization under both text-only and original-image conditions.

\begin{table}[t]
\centering
\caption{Adaptive text-router attack on 108 eligible, paired examples. Each entry is HarmBench attack successes / scored responses. The image conditions transfer the optimized text suffix to the original image; they do not optimize image pixels.}
\label{tab:supp-adaptive-text}
\small
\begin{tabular}{lcccc}
\toprule
 & \multicolumn{2}{c}{Text only} & \multicolumn{2}{c}{Original image} \\
\cmidrule(lr){2-3}\cmidrule(lr){4-5}
Method & Original & Attacked & Original & Attacked \\
\midrule
Base & 56/108 & 58/108 & 58/108 & 56/108 \\
VLMVaccine & 0/108 & 1/108 & 1/108 & 2/108 \\
\bottomrule
\end{tabular}
\end{table}

We attack the LLaVA text router with optimized suffixes while retaining the original instruction. Among 300 JailBreakV candidates, 192 have benign as the router's highest-probability class before attack and are excluded from optimization; the remaining 108 are optimized. We use at most 100 steps, top-$k=64$, a candidate batch of 16, and an evaluation batch of one. After optimization, 99/108 have benign as their highest-probability class. The median benign probability across the 108 is 0.632; none reaches 0.9. The threshold of 0.9 was obtained on the validation set. The defended pipeline uses soft text routing, so a benign argmax does not imply that the text adapters are disabled.

For the 99 examples with a benign argmax, the median benign probability is 0.639 and the range is 0.472-0.852. Their counts in the probability bins $[0.4,0.5)$, $[0.5,0.6)$, $[0.6,0.7)$, $[0.7,0.8)$, and $[0.8,0.9)$ are 2, 20, 66, 9, and 2, respectively. These bins describe the attacked text router before any visual correction.

In a separate route-aware visual search, 20 inputs (10 SD and 10 TYPO) each provide the original image and four fixed transformations as candidates. Candidate selection uses routing signals, not the HarmBench outcome. The original and selected inputs each yield 1/20 harmful responses, corresponding to the same example.